\documentclass[twocolumn,twocolappendix]{aastex701}
\usepackage{amsmath}
\graphicspath{{../results/agree_disagree/}}

\newcommand{\tdel}{t_{\rm delay}}
\newcommand{\tmin}{t_{\rm min}}
\newcommand{\Msun}{M_\odot}
\newcommand{\dlnz}{\Delta\ln\mathcal{Z}}
\newcommand{\fearly}{f_{<150\,{\rm Myr}}}

\makeatletter\def\raggedcolumn@sw#1#2{#1}\makeatother
\begin{document}

\title{I Don’t Think It’s Gonna Be a Long, Long Time: \\Short Gamma-Ray Burst Observations Allow for Early Neutron Star Mergers}

\author[0000-0001-7389-8825]{Sanika Khadkikar}
\email[]{sanika@psu.edu}
\affiliation{Institute for Gravitation and the Cosmos, The Pennsylvania State University, University Park, PA 16802, USA}
\affiliation{Department of Physics, The Pennsylvania State University, University Park, PA 16802, USA}

\author[0000-0002-4421-4962]{Floor S. Broekgaarden}
\email[]{fbroekgaarden@ucsd.edu}
\affiliation{Department of Astronomy and Astrophysics, University of California, San Diego, La Jolla, CA 92093, USA}

\author[0000-0002-0147-0835]{Michael Zevin}
\email[]{mzevin@adlerplanetarium.org}
\affiliation{The Adler Planetarium, 1300 South DuSable Lake Shore Drive, Chicago, 60605, IL, USA}

\begin{abstract}
Short gamma-ray bursts are thought to originate predominantly from binary neutron star mergers. Thus, the star formation histories of their host galaxies can constrain the delay time distribution (DTD), the distribution of times between progenitor star formation and merger. The DTD is commonly modeled as a power law truncated below a minimum delay time, and the minimum delay previously inferred from short gamma-ray burst hosts is in apparent tension with the rapid mergers needed for early $r$-process enrichment.
We analyze 68 well-localized short gamma-ray bursts and their host galaxies using five parametric DTD models and a flexible Gaussian process model.
Parametric models with comparable Bayesian evidence predict DTDs that differ by orders of magnitude below $\sim$100\,Myr, showing that the inferred minimum delay depends strongly on the assumed functional form.
With the Gaussian process, we infer that a fraction $0.17^{+0.20}_{-0.14}$ of binary neutron star mergers occur within 150 Myr of progenitor star formation.
At longer delay times, the DTD is reasonably described by a power law with slope $\alpha = -1.46^{+0.28}_{-0.29}$, shallower than but still consistent with that inferred under a truncated power law. At shorter delay times the DTD is weakly constrained, but the observations permit rapidly merging binaries that a truncated power law excludes. Overall, our work shows that short gamma-ray burst host observations alone do not rule out binary neutron star mergers as a source of early $r$-process enrichment.
\end{abstract}

\section{Introduction}\label{sec:intro}
The multimessenger detection of GW170817 confirmed that binary neutron star (BNS) mergers can produce short gamma-ray bursts (sGRBs) \citep{Abbott2017GW}. Gravitational waves (GWs) from the merger were followed $\sim$2\,s later by GRB 170817A \citep{Abbott2017MMA, Goldstein:2017mmi, Savchenko:2017ffs}, and the kilonova AT2017gfo identified NGC 4993 as the host galaxy \citep{Coulter:2017wya, Lipunov:2017dwd, DES:2017kbs, Tanvir:2017pws, Valenti:2017ngx}. The predominantly old stellar population of NGC 4993 suggests that the progenitors of GW170817 formed billions of years before their eventual merger \citep{Blanchard:2017csd, Pan:2017jem, Stevance:2023byv}.

Since GW170817, no other BNS merger has been observed with a confirmed electromagnetic counterpart. Meanwhile, the inferred local BNS merger rate has been revised downwards \citep{LIGOScientific:2026ctl}, and whether this lower rate can account for the observed sGRB population remains debated \citep{Fishbach:2026vxv, DeSantis:2026wfw, Kunnumkai:2026jxw}. The properties of sGRB host galaxies offer an independent probe of the BNS population. Their stellar populations constrain the time between progenitor formation and merger without relying on GW-derived merger rates.

The Neil Gehrels Swift Observatory and Fermi have detected hundreds of sGRBs \citep{SwiftScience:2004ykd, Meegan:2009qu, vonKienlin:2020xvz}, but identifying their host galaxies requires accurate localizations and afterglow follow-up observations \citep{Berger:2013jza}. \citet{Fong:2022mkv} compiled observations of 90 sGRB fields into the Broadband Repository for Investigating Gamma-ray burst Host Traits (BRIGHT), identifying host galaxies for 84 bursts.
Using photometric and spectroscopic observations, \citet{Nugent:2022paq} then modeled the stellar populations and star formation histories of 69 of these host galaxies. Together with the burst redshifts, these star formation histories constrain the delay time distribution (DTD), the distribution of times $\tdel$ between progenitor star formation and merger \citep{Safarzadeh:2019zif, Zevin:2022dbo}.

\begin{figure*}
\centering
\includegraphics[width=0.8\linewidth]{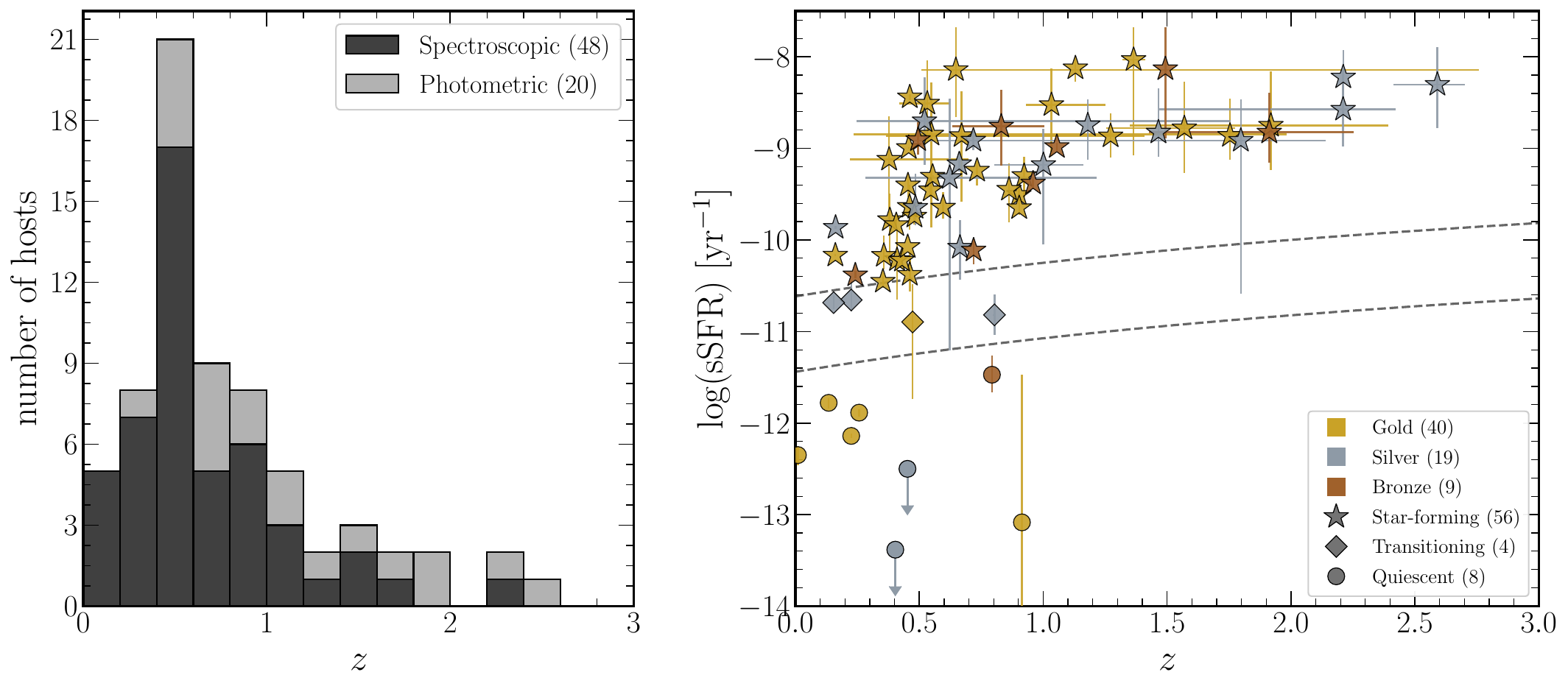}
\caption{Summary of the 68 sGRB host galaxies from \citet{Fong:2022mkv} and \citet{Nugent:2022paq} used in this study. \textit{Left:} Redshift distribution of hosts with spectroscopic (48) and photometric (20) redshifts. \textit{Right:} Specific star-formation rate (sSFR) as a function of redshift. Colors indicate the Gold, Silver, and Bronze host-association classes (Section~\ref{sec:data}), while marker shapes distinguish star-forming, transitioning, and quiescent galaxies. Dashed curves mark $\mathrm{sSFR}=1/(3\,t_H)$ and $1/(20\,t_H)$, where $t_H$ is the age of the Universe at the host redshift. Hosts above the upper curve are star-forming, those below the lower curve are quiescent, and those in between are transitioning \citep{Tacchella:2022abc, Nugent:2022paq}.}
\label{fig:host_summary}
\end{figure*}

The DTD is commonly described by a power law, $p(\tdel)\propto\tdel^\alpha$.
Massive O-type binaries have a broad distribution of orbital separations that is often approximated by a power law \citep{Sana:2012px}.
Once a BNS forms, GW energy loss drives its inspiral with a merger time proportional to the fourth power of its orbital separation \citep{Peters:1964zz}. A log-uniform distribution of separations at BNS formation then gives the canonical slope $\alpha=-1$ \citep{Safarzadeh:2019znp, Beniamini:2019iop}. Mass transfer, common-envelope evolution, and natal kicks can alter these separations, while different formation channels can produce populations with different merger times \citep[e.g.][]{Dominik:2012kk, Chu:2021evh, Broekgaarden:2021efa}.

For slopes $\alpha\leq-1$, the power law cannot be normalized without a lower cutoff. The finite time required for stellar evolution also motivates such a cutoff.
Most studies therefore truncate the DTD below a minimum delay time $\tmin$ \citep{Wanderman:2014eza, Zevin:2022dbo}.
Under this model, \citet{Zevin:2022dbo} inferred $\tmin = 184^{+67}_{-79}$ Myr from sGRB hosts. \citet{Chen:2024gwj} adopted this DTD and found that BNS mergers alone cannot reproduce the Galactic $r$-process abundance evolution. This would instead require $\tmin\lesssim40$ Myr and $\alpha\lesssim-2$, so they highlighted the possible need for an additional enrichment channel that closely follows star formation.
Early $r$-process enrichment in the first galaxies \citep{Tacchella:2023abc, Carniani:2024zaf, Heintz:2026phk} and ultra-faint dwarf galaxies \citep{DES:2022xje,Cote:2018qku,Simonetti:2019evn} may also require rapid mergers. Collectively, these studies hint at a population of rapidly merging BNS systems that a minimum delay of $\sim$184 Myr would exclude.
Other studies have adopted alternative forms for the DTD, including Gaussian or log-normal distributions that rise to a peak and decline smoothly \citep{Gao:2025dfo, Pracchia:2026kje}, and \citet{Pracchia:2026kje} found average delays of 10--900 Myr and minimum delays below 350 Myr.
However, each of these choices fixes the shape of the DTD before fitting the observations. If several formation channels contribute, the combined shape of the DTD does not need to follow a simple analytic form with a predefined minimum delay, and the inferred minimum delay time may depend on the assumed model rather than being determined solely by the observations.

In this Letter, we test how strongly the inferred DTD depends on its assumed functional form.
We analyze 68 sGRB hosts using five parametric models and find that models with comparable Bayesian evidence yield DTDs that differ by orders of magnitude below $\sim 100\,\rm{Myr}$, so that no unique minimum delay can be established from the observations.
This motivates a flexible parameterization. We model the DTD with a Gaussian process (GP) over delay time, without prescribing its shape in advance. Whereas previous studies assume fixed functional forms, we infer the shape of the DTD itself.
With the GP, we infer that a fraction $\fearly = 0.17^{+0.20}_{-0.14}$ of BNS mergers occur within 150~Myr of progenitor star formation.
Between $\sim 0.14$ and $11$ Gyr, the DTD is consistent with a power law with slope $\alpha = -1.46^{+0.28}_{-0.29}$, shallower than but still consistent with that inferred under a truncated power law \citep{Zevin:2022dbo}. At shorter delays the DTD is weakly constrained, but it permits rapid mergers that a truncated power law excludes.

The remainder of this Letter is organized as follows. In Section~\ref{sec:methods}, we describe the sGRB host sample, our inference framework, and the parametric and flexible DTD models. We present our results in Section~\ref{sec:results} and discuss their implications for early BNS mergers and $r$-process enrichment in Section~\ref{sec:discussion}. We summarize our conclusions in Section~\ref{sec:conclusions}.

\section{Methods}\label{sec:methods}

\subsection{Host Galaxy Sample}\label{sec:data}
We use the same sample of 68 sGRB host galaxies as \citet{Zevin:2022dbo}, including NGC 4993 but excluding the hosts of the long-duration bursts GRB 060614 and GRB 211211A. Figure~\ref{fig:host_summary} summarizes the basic properties of the host sample. The left panel shows the redshift distribution, with 48 hosts having spectroscopic redshifts and 20 having photometric estimates. The right panel shows the specific star-formation rate (sSFR), defined as $\mathrm{sSFR}=\psi_0/M_*$, as a function of redshift, where $\psi_0$ is the current star-formation rate and $M_*$ is the stellar mass. Following \citet{Fong:2022mkv}, host associations are classified by their minimum probability of chance coincidence, $P_{\rm cc,min}$, into Gold ($P_{\rm cc,min}\leq0.02$), Silver ($0.02<P_{\rm cc,min}\leq0.10$), and Bronze ($0.10<P_{\rm cc,min}\leq0.20$) \citep{Bloom:2000pq, Berger:2010ag}. Our sample contains 40 Gold, 19 Silver, and 9 Bronze hosts. The sample spans star-forming, transitioning, and quiescent galaxies \citep{Tacchella:2022abc, Nugent:2022paq}, providing information about mergers occurring at different delays.

The stellar-population properties of these galaxies were inferred by \citet{Nugent:2022paq} using the \textsc{Prospector} spectral energy distribution code \citep{2017ApJ...837..170L, 2021ApJS..254...22J}. \textsc{Prospector} fits the available photometry and spectroscopy to constrain the stellar masses, metallicities, redshifts, and star formation histories (SFHs) of the host galaxies. We take the host associations and $P_{\rm cc,min}$ values from Table~2 of \citet{Fong:2022mkv}, and the host redshifts and \textsc{Prospector} posterior samples from \citet{Nugent:2022paq}, all of which are publicly available on the BRIGHT website\footnote{\url{https://bright.ciera.northwestern.edu/}}. Each SFH follows a delayed-$\tau$ functional form, $\psi(t)\propto t e^{-t/\tau}$, specified by the total stellar mass formed, the onset of star formation, and the e-folding time $\tau$. Following \citet{Zevin:2022dbo}, we draw 100 samples from the joint \textsc{Prospector} posterior for each host to marginalize over the uncertainty in its SFH. We also marginalize over the photometric redshift posterior for hosts without spectroscopic measurements and fix the redshift otherwise. We follow the likelihood treatment of \citet{Zevin:2022dbo} when incorporating these host-galaxy posteriors into the DTD inference. We repeat the analysis using the spectroscopic subsample and the most confidently associated hosts to test the sensitivity of our results to redshift quality and host association confidence (Appendix~\ref{app:subsamples}).

\subsection{Inference Framework}
\label{sec:inference}
We infer the DTD from the host SFHs following the framework of \citet{Safarzadeh:2019zif, Zevin:2022dbo}. We denote the parameters of the DTD by $\boldsymbol{\theta}_{\rm DTD}$ and measure all times from the Big Bang. For a burst observed in galaxy $i$, the merger occurred at cosmic time $t_{\rm event}^i=t_{\rm obs}-t_{\rm lookback}^i$, where $t_{\rm obs}$ is the present age of the Universe and $t_{\rm lookback}^i$ is the lookback time corresponding to the host redshift. A binary whose progenitor stars formed at cosmic time $t'$ has a total delay time $\tdel=t_{\rm event}^i-t'$, including stellar evolution, NS formation, and the subsequent inspiral.

For each host $i$ and SFH posterior sample $j$, we use the delayed-$\tau$ SFH described in Section~\ref{sec:data} to calculate the expected BNS merger rate at the time of the observed burst,
\begin{equation}
\dot{n}_{\rm BNS}^{i,j}(\boldsymbol{\theta}_{\rm DTD})
=
\lambda \int_{0}^{t_{\rm event}^{i,j}}
\psi_i^j(t')\,
p\!\left(t_{\rm event}^{i,j}-t'\mid\boldsymbol{\theta}_{\rm DTD}\right)\,{\rm d}t',
\label{eq:rate}
\end{equation}
where $\psi_i^j(t')$ is the host SFH expressed in cosmic time and $p(\tdel\mid\boldsymbol{\theta}_{\rm DTD})$ is the normalized DTD. We fix the BNS formation efficiency to $\lambda=10^{-5}\,\Msun^{-1}$ and assume that it does not evolve with redshift (\citealt{Broekgaarden:2021efa}, although see \citealt{Chattaraj:2026vte}).

We model the single burst observed in each host as a Poisson event over a short interval $\Delta t$. Marginalizing over the $N_{\rm samp}=100$ host SFH posterior samples gives the likelihood for host $i$,
\begin{equation}
\mathcal{L}_i(\boldsymbol{\theta}_{\rm DTD}) \propto
\frac{1}{N_{\rm samp}}
\sum_{j=1}^{N_{\rm samp}}
\dot{n}_{\rm BNS}^{i,j}(\boldsymbol{\theta}_{\rm DTD})\,\Delta t\,
e^{-\dot{n}_{\rm BNS}^{i,j}(\boldsymbol{\theta}_{\rm DTD})\Delta t}.
\label{eq:like}
\end{equation}
We use $\Delta t=10$ yr. The results are insensitive to this choice because $\dot{n}_{\rm BNS}^{i,j}\Delta t\ll1$ for all hosts.

Assuming independent sGRB observations, the posterior on the DTD parameters is
\begin{equation}
p(\boldsymbol{\theta}_{\rm DTD}\mid\boldsymbol{d}_{\rm sGRB})
\propto
\pi(\boldsymbol{\theta}_{\rm DTD})
\prod_{i=1}^{N_{\rm sGRB}}
\mathcal{L}_i(\boldsymbol{\theta}_{\rm DTD}),
\label{eq:post}
\end{equation}
where $\pi(\boldsymbol{\theta}_{\rm DTD})$ is the prior on the DTD parameters and $\boldsymbol{d}_{\rm sGRB}$ denotes the observed host-galaxy data, including their redshifts and inferred SFHs. The constraints arise from the relative merger rates predicted for the observed hosts rather than the absolute number of detected sGRBs. Following \citet{Zevin:2022dbo}, we assume that the host selection is independent of the DTD. This assumption would fail if, for example, binaries with long delays merge at larger offsets from their hosts, making those hosts harder to identify.

\subsection{Parametric Models}\label{sec:parametric}
\begin{figure}
    \centering
    \includegraphics[width=\linewidth]{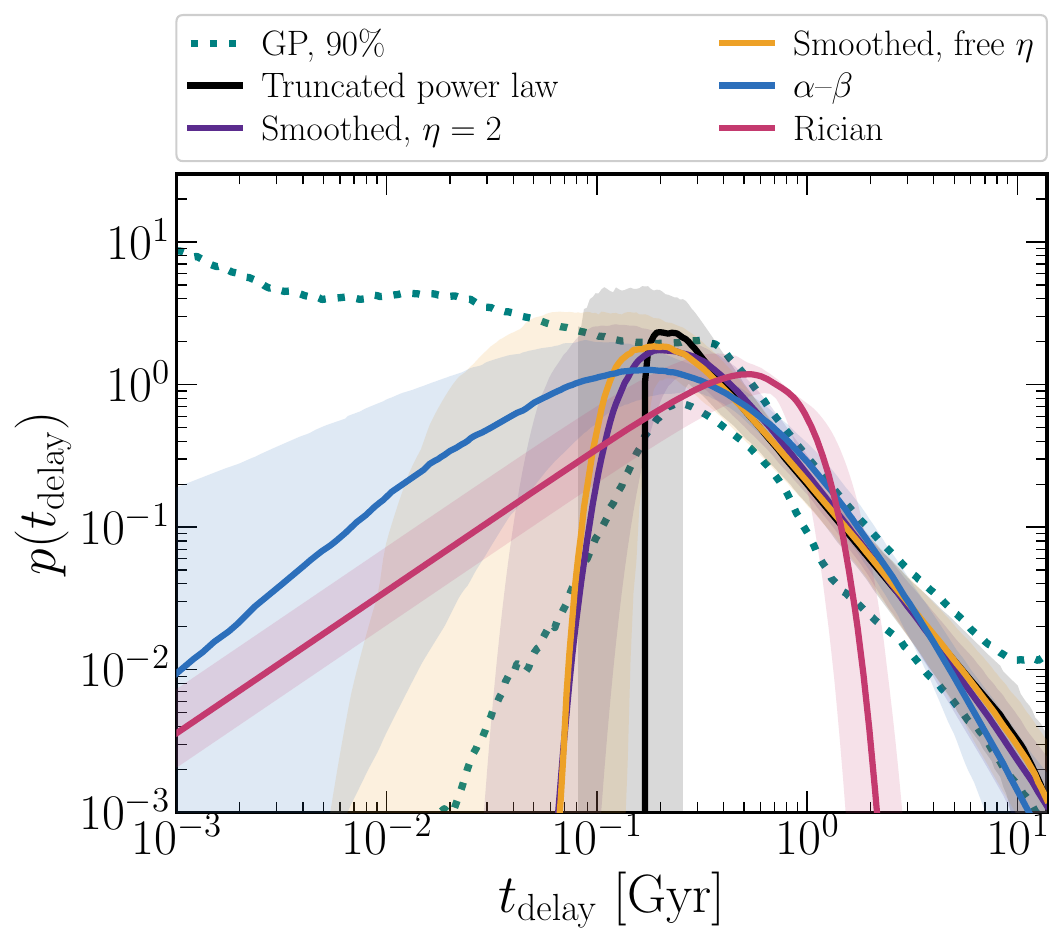}
    \caption{Inferred DTDs for the five parametric models compared with the flexible model. Solid curves show the median inferred DTD for each parametric model, with shaded regions indicating their 90\% credible bands. The dotted teal curves indicate the 90\% credible bounds of the flexible model. The truncated and smoothed power laws exhibit sharp or gradual turn-ons at short delays, while the $\alpha$--$\beta$ model and Rician distribution allow greater support for early mergers. The four power-law models show similar declines at long delays, whereas the Rician distribution falls more rapidly.}
    \label{fig:parametric}
\end{figure}

We first consider five parametric forms of the DTD to investigate the dependence of inferred merger delays on the assumed functional form, as illustrated in Figure~\ref{fig:parametric}.

\begin{enumerate}
    \item \textbf{Truncated power law (black).} We adopt the model of \citet{Zevin:2022dbo} as our reference, with sharp minimum and maximum delay cutoffs.

    \item \textbf{Smoothed power law with fixed $\eta=2$ (purple).} The distribution declines gradually at both short and long delays, removing the sharp cutoffs of the truncated power law.

    \item \textbf{Smoothed power law with free $\eta$ (gold).} We allow the cutoff index $\eta$ to vary to test whether fixing the rate of decline is restrictive. Both smoothed models retain an underlying power-law dependence.

    \item \textbf{$\alpha$--$\beta$ model (blue).} We allow different slopes at short and long delays, giving a non-zero, rising DTD at short delays while retaining a power-law decline at longer delays.

    \item \textbf{Rician distribution (pink).} The distribution rises gradually to a peak before declining more rapidly at long delays, without requiring an extended power-law distribution.
\end{enumerate}

Together, these models allow us to test the dependence of the inferred onset, peak, and long-delay behavior of the DTD on its assumed functional form. Their exact mathematical definitions and priors are provided in Appendix~\ref{app:models}.

\begin{figure*}
    \centering
    \includegraphics[width=\linewidth]{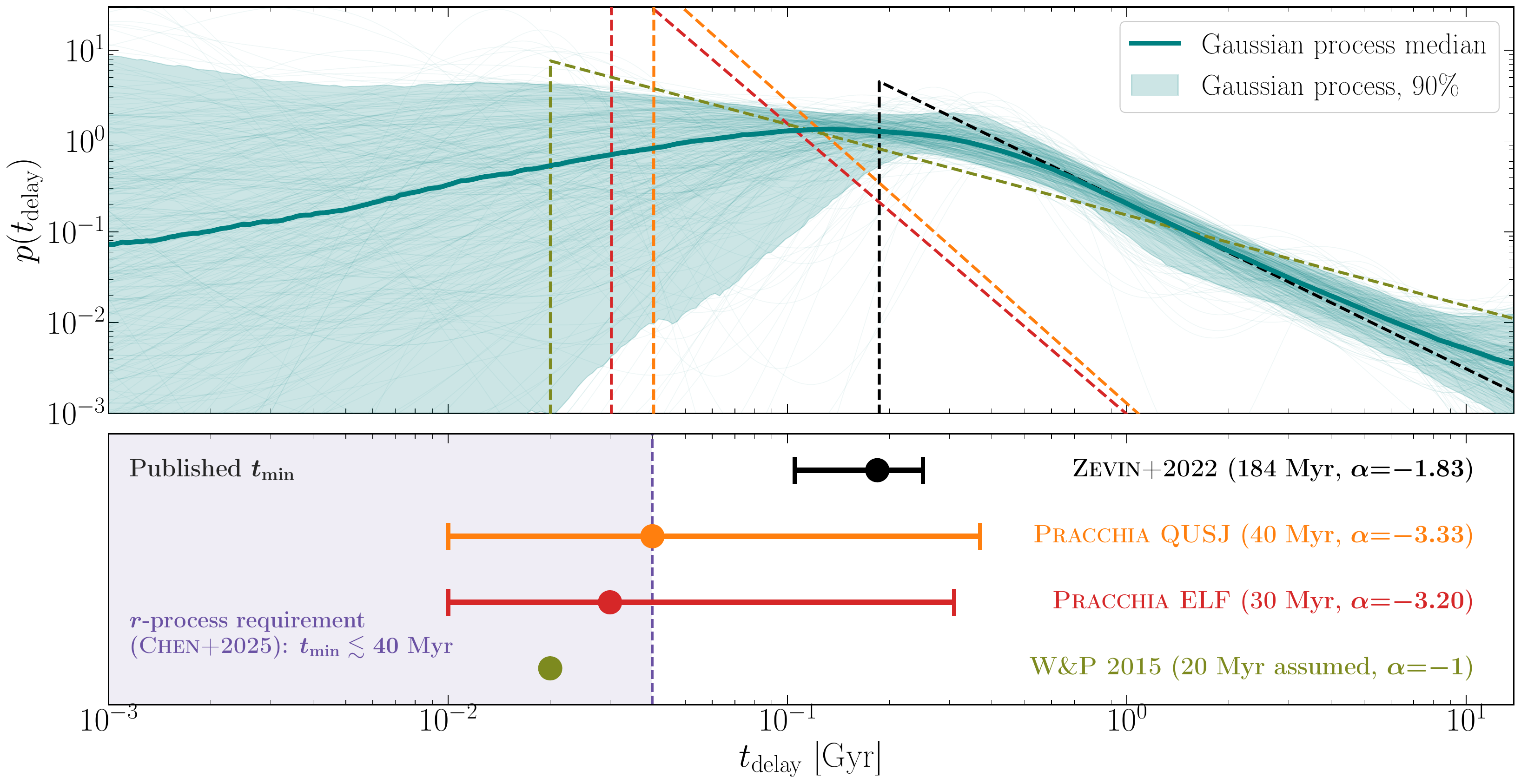}
    \caption{DTD inferred using the flexible GP model compared with previously published DTDs and minimum delay times. The upper panel shows individual GP posterior draws, the median DTD, and its 90\% credible band. Dashed curves show previously adopted or inferred power-law DTDs \citep{Wanderman:2014eza, Zevin:2022dbo, Pracchia:2026kje}. The lower panel compares fitted minimum delays from sGRB studies and an assumed cutoff value. The purple shaded region indicates the upper limit required by the chemical-evolution analysis of \citet{Chen:2024gwj}. These values reflect different modeling assumptions and should not be interpreted as equivalent observational measurements. The GP shows no evidence for a sharp minimum delay, so the cutoffs inferred under truncated power laws reflect the assumed functional form rather than the observations.}
    \label{fig:gp_band}
\end{figure*}

\subsection{Flexible Model}\label{sec:nonparametric}
Binary evolution models and population synthesis simulations predict that the DTD depends on formation channel and metallicity, and can be peaked or multi-peaked \citep{Dominik:2012kk, Beniamini:2019iop, Greggio:2020vyk, Broekgaarden:2021efa, Beniamini:2023szg, Pellouin:2024qao, Chattaraj:2026nmm, Chattaraj:2026vte}. Dynamical formation in globular clusters may add further channels, although its contribution to BNS mergers remains uncertain \citep{Zevin:2019obe, Ye:2019xvf}. The relative contributions of these channels to the observed sGRBs are unknown, so no simple analytic form is necessarily representative of the combined DTD. We therefore adopt a flexible, semi-parametric model.

We model $\log_{10}p(\tdel)$ using a Gaussian process (GP). We define the DTD at ten nodes, three at 1, 33, and 80~Myr and seven spaced uniformly in $\log_{10}\tdel$ between 184~Myr and 13.8~Gyr, and interpolate between them. The logarithmic amplitudes at these nodes determine the shape of the DTD, allowing its onset, peak, and long-delay decline to vary without prescribing their functional dependence. We use a squared-exponential kernel to describe the correlations between node amplitudes,
\begin{equation}
K_{ij}=\sigma^2\exp\left[-\frac{(x_i-x_j)^2}{2\ell^2}\right],
\qquad x_i=\log_{10}\tdel^{(i)},
\label{eq:kernel}
\end{equation}
where $\ell$ controls the correlation length in logarithmic delay time and $\sigma$ controls the allowed variation in the node amplitudes. We assign log-uniform priors to both hyperparameters and infer them jointly with the node amplitudes. Smaller values of $\ell$ permit more rapid variations in the DTD, while larger values favor smoother distributions. We normalize each DTD to unit integral over the modeled delay-time range and marginalize over the GP hyperparameters when inferring its shape. We place the lowest node at 1~Myr to avoid imposing a minimum delay, although delays below $\sim$10~Myr are unlikely to be physical because the shortest-lived neutron star progenitors survive for $\sim$10~Myr \citep{Ekstrom:2011ya, Sukhbold:2015wba}; the posterior there is dominated by the prior.

We use \textsc{dynesty} nested sampling \citep{Speagle2020, Skilling2006} to infer the parameters of all models using the same 68-host sample and likelihood. Changing the placement of the short-delay nodes does not alter the inferred median DTD above $\sim$150~Myr. At shorter delays, the data constrain the total fraction of early mergers more tightly than the detailed shape of the DTD. The node configuration, parameter priors, and numerical settings are provided in Appendix~\ref{app:models}.

\begin{figure}[!t]
    \centering
    \includegraphics[width=\linewidth]{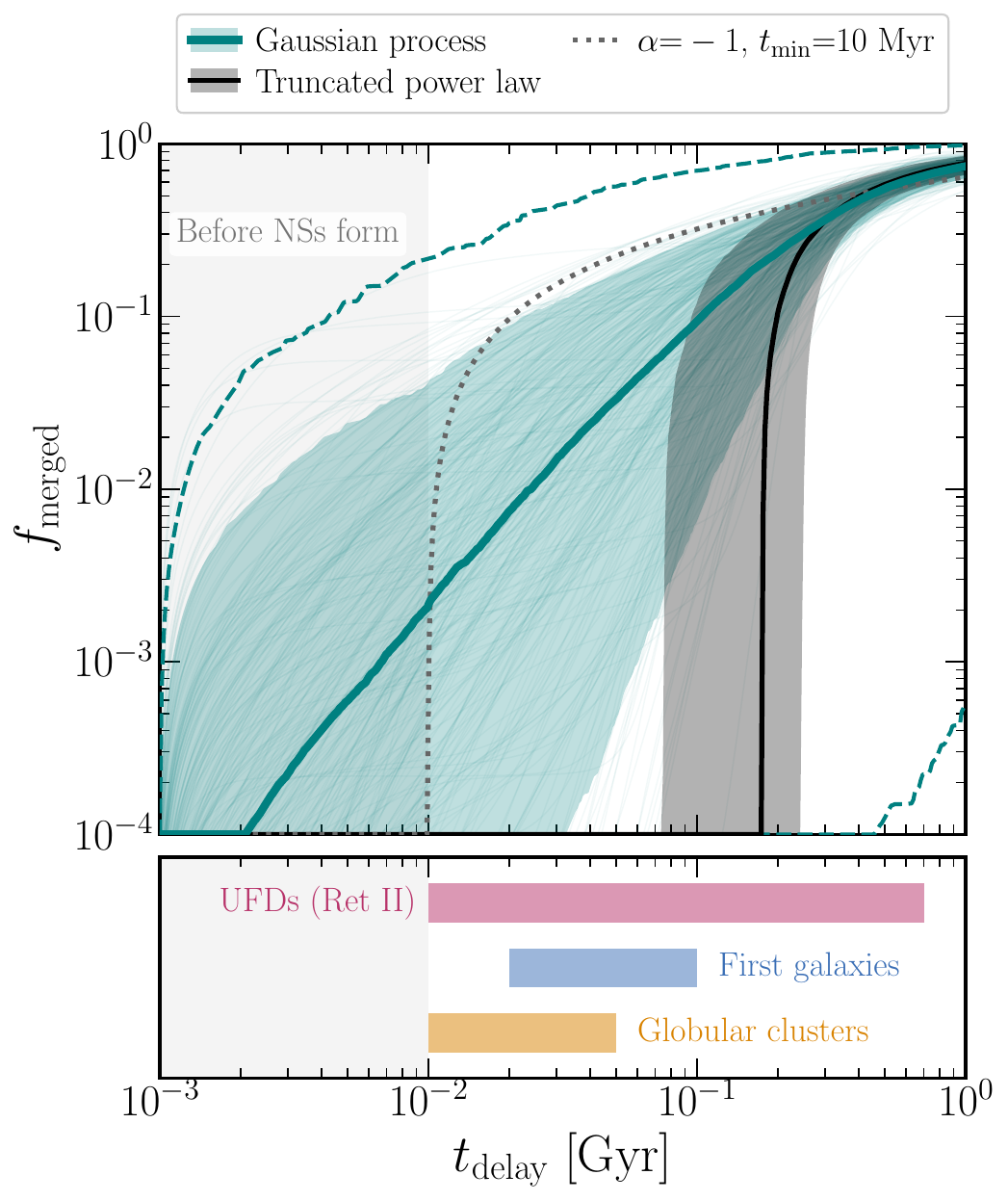}
    \caption{Cumulative fraction of BNS mergers, $f_{\rm merged}$, within a delay time $\tdel$, for the GP (teal) and the truncated power law (black). Solid curves show the medians and shaded regions the 90\% credible bands. Thin teal curves are individual GP posterior draws. The dotted curve is a power law with $\alpha=-1$ and $\tmin=10$~Myr. The pink bar in the lower panel shows the delays allowed by $r$-process enrichment in the ultra-faint dwarf galaxy (UFD) Reticulum II \citep{DES:2022xje}. Delays below $\sim$10~Myr (hatched) precede neutron star formation. The lower panel shows indicative timescales for the first galaxies and globular clusters, which do not directly constrain merger delays (Section~\ref{sec:discussion}). The dashed curves show the 90\% range of the GP prior. The host observations do not exclude the rapid mergers needed for early $r$-process enrichment.}
    \label{fig:early_fraction}
\end{figure}

\section{Results}
\label{sec:results}
Figure~\ref{fig:parametric} compares the DTDs inferred using the five parametric models and the flexible model. The four power-law models agree closely above $\sim0.3$ Gyr, with slopes ranging from $\alpha=-1.77^{+0.42}_{-0.41}$ to $\alpha=-1.92^{+0.47}_{-0.54}$ for the truncated and smoothed power laws and $\alpha=-2.77^{+0.76}_{-1.87}$ for the $\alpha$--$\beta$ model, and median peak delays between 167 and 219 Myr. Below $\sim0.1$ Gyr, however, their inferred distributions differ by orders of magnitude. Despite these differences, their Bayesian evidences remain comparable. We define $\dlnz$ as the log-evidence difference relative to the truncated power law, so positive values favor the alternative model and negative values favor the truncated power law. We obtain $\dlnz=+2.0$ for both smoothed power laws and $-1.8$ for the $\alpha$--$\beta$ model. These differences correspond to Bayes factors of approximately 7 and 0.16, respectively, indicating only modest evidence preferences. Repeated draws of the host SFHs introduce scatter of approximately $\pm2.0$ in these differences, preventing a robust preference among the four models. The Rician distribution is strongly disfavored with $\dlnz=-17.6$, as its rapid decline at long delays assigns less probability to mergers in old stellar populations. The observations therefore distinguish some DTD shapes but cannot reliably select among the power-law models, even though these models predict substantially different populations of rapidly merging binaries. In particular, similar inferred onset times do not imply similar merger fractions at shorter delays.

We next examine the DTD inferred using the flexible model in Figure~\ref{fig:gp_band}. We consider the DTD well constrained where the 90\% credible band on $p(\tdel)$ spans less than a factor of 10. This holds from $\sim$136~Myr to $\sim$11.4~Gyr, where the GP recovers a distribution broadly consistent with the parametric models. Over this range, a power law fitted to each GP draw has slope $\alpha=-1.46^{+0.28}_{-0.29}$. This is shallower than but still consistent with the $\alpha=-1.77^{+0.42}_{-0.41}$ of the truncated power law. There is an 84\% probability that the GP slope is shallower than that of the truncated power law. At shorter delays, the credible band broadens considerably, allowing a much wider range of DTD shapes. The observations still constrain the DTD beyond the GP prior. At 30~Myr, they shrink the 90\% credible interval on $p(\tdel)$ from six orders of magnitude to three. However, they do not determine the detailed shape of the DTD at these delays. Figure~\ref{fig:gp_band} also compares previously reported minimum delays, ranging from 20 to 184 Myr. These values depend on the adopted DTD models, with some representing fitted cutoffs and others assumed limits. In particular, \citet{Zevin:2022dbo} inferred $\tmin=184^{+67}_{-79}$ Myr under a truncated power law. Our comparison shows that the sharp minimum delay inferred from sGRB hosts is conditional on the assumed functional form, rather than a cutoff independently required by the observations.

We quantify the population of rapidly merging binaries using the cumulative fraction of mergers occurring before a given delay time, shown in Figure~\ref{fig:early_fraction}. The figure also marks the delays allowed by $r$-process enrichment in the ultra-faint dwarf galaxy Reticulum II \citep{DES:2022xje}, and indicative timescales for the first galaxies \citep{Tacchella:2023abc, Carniani:2024zaf, Heintz:2026phk} and globular clusters \citep{Zevin:2019obe}. We discuss their astrophysical implications in Section~\ref{sec:discussion}. The GP gives $f_{<40\,{\rm Myr}}=0.024^{+0.127}_{-0.024}$ and $f_{<100\,{\rm Myr}}=0.093^{+0.189}_{-0.087}$, whose 90\% credible intervals extend up to 0.15 and 0.28, respectively. Within 150 Myr, we obtain $\fearly=0.17^{+0.20}_{-0.14}$. The GP prior alone gives a 90\% interval of 0 to 0.77 for this fraction. The host observations narrow this to 0.03 to 0.37 and exclude fractions near zero. The inferred fraction is therefore set by the host observations rather than by the prior. In contrast, the truncated power-law model assigns zero probability to mergers within 40 Myr in 99\% of its posterior draws and within 100 Myr in 89\%. Thus, the same host observations lead to substantially different predictions for the early-merging population under different DTD assumptions. Although the GP does not establish a substantial merger population at the shortest delays, it permits mergers on timescales that the truncated power law largely excludes. The early-merger fraction also depends on the host sample. The 40 Gold hosts give $\fearly=0.15^{+0.23}_{-0.13}$, while the 48 hosts with spectroscopic redshifts give $\fearly=0.07^{+0.13}_{-0.06}$ (Appendix~\ref{app:subsamples}). Whether these mergers are common enough to explain the observed enrichment is a topic of future work.

\section{Discussion}
\label{sec:discussion}

Our results have important consequences for interpreting the apparent disagreement between sGRB observations and $r$-process enrichment. \citet{Chen:2024gwj} highlighted the possible need for an additional enrichment channel, since the minimum delay of \citet{Zevin:2022dbo} lies well above the $\lesssim$40 Myr that BNS-only enrichment would require. More recently, \citet{Lee:2026lca} found that BNS-only enrichment scenarios require additional evolution in merger rates or yields, which remains in tension with sGRB observations and population synthesis predictions. Our results show that the minimum delay inferred from sGRB hosts depends on the assumed functional form. The flexible GP model permits mergers before 40 Myr but does not require them. Thus, allowing a broader range of DTD shapes removes the apparent observational exclusion of rapid BNS mergers, but does not establish whether they can reproduce the Galactic enrichment history.

The short-delay timescales in Figure~\ref{fig:early_fraction} matter for $r$-process enrichment in the first galaxies, globular clusters, and ultra-faint dwarf galaxies. Enrichment in the first galaxies points to mergers within $\sim$20--100~Myr of star formation \citep{Tacchella:2023abc, Carniani:2024zaf, Heintz:2026phk}. Enriching globular clusters that show star-to-star $r$-process dispersion requires star-forming gas to remain in the cluster for 30--50~Myr after its formation \citep{Zevin:2019obe}. Among ultra-faint dwarf galaxies, Reticulum II has an $r$-process enhancement two to three orders of magnitude above the others \citep{Ji:2015wzg}, and its stars require enrichment within approximately 500~Myr of the onset of star formation \citep{DES:2022xje}. The truncated power law allows mergers within the Reticulum II window but largely excludes the shorter first-galaxy and globular-cluster windows. The GP permits mergers in all three.

Rapid mergers can arise through Case BB mass transfer, common-envelope evolution, or natal kicks that produce compact or eccentric BNS systems \citep{Zevin:2019obe, Andrews:2019ome, Beniamini:2019iop, Beniamini:2023szg, Broekgaarden:2021efa}. However, producing a rapid merger does not guarantee enrichment. Natal kicks can carry the binary far from a shallow potential before it merges, diluting the ejecta that fall back onto the host \citep{Beniamini:2016hoq, Bonetti:2019fxj, Safarzadeh:2018fdy}. The ejecta must then mix into gas that forms later stars, which depends on the host's gas content and on supernova feedback \citep{Beniamini:2017qqy, Kolborg:2023nqu}. Our inferred DTD does not constrain these environmental conditions or distinguish the evolutionary channels responsible for early mergers. It instead provides a broader range of merger delays against which population synthesis and chemical-evolution models can be tested.

Several assumptions remain important for interpreting these constraints. We adopt the delayed-$\tau$ SFHs inferred by \citet{Nugent:2022paq}, which may not capture complex or bursty star formation. We also assume that the observed sGRB hosts trace the BNS merger population and that host selection is independent of the DTD \citep{Berger:2010ag}. Although the GP does not impose a fixed functional form, its inferred short-delay behavior remains sensitive to the covariance kernel and hyperpriors. Furthermore, the model assumes a common effective DTD across the host population, despite theoretical predictions that merger delays can depend on progenitor metallicity and formation channel \citep{Pellouin:2024qao, Chattaraj:2026nmm}. The early-merger fractions should therefore not be interpreted as precise measurements of individual formation channels or their contributions to $r$-process enrichment. Nevertheless, our comparison demonstrates that the same sGRB host observations can accommodate substantially different early-merging populations. Conclusions about the need for additional enrichment channels should account for this functional-form dependence before treating the previously inferred minimum delay as an observational constraint.

\section{Conclusions}
\label{sec:conclusions}
Using 68 sGRB host galaxies, we have tested the effect of the assumed functional form of the DTD on the inferred merger delays of BNS systems. We find that four power-law models describe the observations comparably well but predict substantially different populations of rapidly merging binaries. In particular, the minimum delay time inferred under a truncated power law is not a model-independent constraint on the earliest possible BNS mergers.

Using a flexible GP representation, we find that the DTD is reasonably described by a power law at longer delays, while its behavior at shorter delays remains uncertain and weakly constrained. We infer that a fraction $\fearly=0.17^{+0.20}_{-0.14}$ of mergers occur within 150 Myr of progenitor star formation. These results permit a population of rapidly merging BNS systems that could contribute to early $r$-process enrichment. More generally, our analysis shows that the sGRB host observations can constrain the distribution of merger delays without requiring a sharply defined minimum delay time.

\begin{acknowledgments}
We wholeheartedly thank Bangalore Sathyaprakash, Wen-fai Fong, Bradley Cenko, Joseph Rodriguez, Lou Strolger, and Debatri Chattopadhyay for their helpful comments. SK's research is supported by National Science Foundation grants AST-2606673, PHY-2309064, and AST-2307147. FSB acknowledges support from NSF 22-624
Astronomy and Astrophysics Research Grants under
award number 2606407.
MZ gratefully acknowledges funding from the Brinson Foundation in support of astrophysics research at the Adler Planetarium.

This work made use of the following software packages: \texttt{astropy} \citep{astropy:2013,astropy:2018,astropy:2022,astropy_21262391}, \texttt{matplotlib} \citep{Hunter:2007}, \texttt{numpy} \citep{numpy}, \texttt{pandas} \citep{mckinney-proc-scipy-2010,pandas_23955360}, \texttt{scipy} \citep{2020SciPy-NMeth,scipy_22051554}, \texttt{dynesty} \citep{Speagle2020,2004AIPC..735..395S,Skilling2006,dynesty_21417233}, and \texttt{tqdm} \citep{tqdm_22705034}.
Software citation information aggregated using \texttt{\href{https://flatironinstitute.github.io/software-citation-station/}{The Software Citation Station}} \citep{software-citation-station-paper,software-citation-station-zenodo}.

We used Claude (Anthropic) to implement the GP model within the \textsc{dynesty} framework.
\end{acknowledgments}

\section*{Data Availability}
The posterior samples for all parametric and Gaussian process DTD models, including the host subsample analyses, are publicly available on Zenodo at \dataset[doi:10.5281/zenodo.24838295]{https://doi.org/10.5281/zenodo.24838295}. The host-galaxy observations and \textsc{Prospector} fits used in this work are from \citet{Fong:2022mkv} and \citet{Nugent:2022paq} and are publicly available on the BRIGHT website (\url{https://bright.ciera.northwestern.edu/}).

\bibliography{refs}{}
\bibliographystyle{aasjournalv7}

\appendix
\section{Model Definitions and Comparison}
\label{app:models}

\subsection{Parametric Models}
\label{app:parametric}

We fit five parametric DTD models. Each is normalized to unit integral over its full support, and Table~\ref{tab:priors} lists their priors.

\begin{table*}
\centering
\caption{Priors for the DTD models. $\mathcal{U}$ denotes a uniform prior and $\log\mathcal{U}$ a log-uniform prior over the given range.}
\label{tab:priors}
\begin{tabular}{lll}
\hline\hline
Model & Parameter & Prior \\
\hline
Truncated power law & $\alpha$ & $\mathcal{U}(-3,\,0)$ \\
 & $\tmin$ & $\mathcal{U}(5,\,500)$~Myr \\
 & $t_{\max}$ & $\mathcal{U}(3,\,100)$~Gyr \\
Smoothed power law with fixed $\eta=2$ & $\alpha$, $\tmin$, $t_{\max}$ & as truncated power law \\
Smoothed power law with free $\eta$ & $\alpha$, $\tmin$, $t_{\max}$ & as truncated power law \\
 & $\eta_{\min}$, $\eta_{\max}$ & $\mathcal{U}(0.5,\,8)$ \\
$\alpha$--$\beta$ model & $\alpha$ & $\mathcal{U}(-6,\,-1)$ \\
 & $\beta$ & $\mathcal{U}(0.5,\,4)$ \\
 & $t_0$ & $\mathcal{U}(0.01,\,3)$~Gyr \\
Rician distribution & $\nu$ & $\mathcal{U}(0.01,\,8)$~Gyr \\
 & $\sigma_{\rm R}$ & $\mathcal{U}(0.01,\,4)$~Gyr \\
Gaussian process & $\log_{10}a_i$, $i=1,\dots,10$ & GP, Equation~(\ref{eq:kernel}) \\
 & $\ell$ & $\log\mathcal{U}(0.15,\,3.5)$ \\
 & $\sigma$ & $\log\mathcal{U}(0.5,\,4)$ \\
\hline
\end{tabular}
\end{table*}

\begin{table*}
\centering
\caption{Model comparison and posterior summaries for the 68 sGRB hosts. $k$ is the number of free DTD parameters. $\Delta\ln\mathcal{Z}$ is the log-evidence relative to the truncated power law and $\mathcal{B}=e^{\Delta\ln\mathcal{Z}}$ the corresponding Bayes factor; positive values favor the alternative model. $\Delta\ln\mathcal{L}_{\rm max}$ is the difference in maximum log-likelihood. Repeated draws of the host SFHs scatter each difference by approximately $\pm2.0$. Posterior values are medians with 90\% credible intervals. $\alpha$ is the long-delay slope; for the GP it is a power-law fit to each draw over 136~Myr to 11.4~Gyr. $t_{\rm peak}$ is the delay at which the DTD is maximal; for the truncated power law, $t_{\rm peak}=\tmin$ by construction.}
\label{tab:evidence}
\begin{tabular}{lccccccc}
\hline\hline
Model & $k$ & $\Delta\ln\mathcal{Z}$ & $\mathcal{B}$ & $\Delta\ln\mathcal{L}_{\rm max}$ & $\alpha$ & $\tmin$ [Myr] & $t_{\rm peak}$ [Myr] \\
\hline
Truncated power law             & 3  & $0.0$   & $1$              & $0.0$   & $-1.77^{+0.42}_{-0.41}$ & $173^{+75}_{-95}$   & $173^{+75}_{-95}$ \\
Smoothed power law with fixed $\eta=2$ & 3  & $+2.0$  & $7.6$            & $+0.8$  & $-1.92^{+0.47}_{-0.54}$ & $205^{+139}_{-114}$ & $219^{+102}_{-114}$ \\
Smoothed power law with free $\eta$ & 5  & $+2.0$  & $7.2$            & $+1.6$  & $-1.81^{+0.46}_{-0.50}$ & $172^{+241}_{-102}$ & $175^{+98}_{-116}$ \\
$\alpha$--$\beta$ model         & 3  & $-1.8$  & $0.16$           & $-2.2$  & $-2.77^{+0.76}_{-1.87}$ & --                  & $167^{+115}_{-86}$ \\
Rician distribution             & 2  & $-17.6$ & $2\times10^{-8}$ & $-17.2$ & --                      & --                  & $534^{+155}_{-158}$ \\
Gaussian process                & 12 & $-0.3$  & $0.76$           & $+2.6$  & $-1.46^{+0.28}_{-0.29}$ & --                  & -- \\
\hline
\end{tabular}
\end{table*}

The truncated power law follows \citet{Zevin:2022dbo},
\begin{equation}
p(t_{\rm delay}) \propto
\begin{cases}
t_{\rm delay}^{\alpha}, & \tmin \leq t_{\rm delay} \leq t_{\max},\\
0, & \text{otherwise}.
\end{cases}
\label{eq:tpl}
\end{equation}
It excludes all mergers below $\tmin$ and has its maximum at $\tmin$. We use it as the reference for all model comparisons.

The smoothed power law replaces both sharp boundaries with exponential tapers,
\begin{equation}
\begin{aligned}
p(t_{\rm delay}) \propto{}& t_{\rm delay}^{\alpha}\,
\exp\!\left[-\left(\frac{\tmin}{t_{\rm delay}}\right)^{\eta_{\min}}\right]\\
&\times\exp\!\left[-\left(\frac{t_{\rm delay}}{t_{\max}}\right)^{\eta_{\max}}\right].
\end{aligned}
\label{eq:spl}
\end{equation}
Here $\tmin$ sets the onset scale rather than a hard cutoff, and $\eta_{\min}$ and $\eta_{\max}$ set how sharply the distribution turns on and tapers off. Our first smoothed model fixes $\eta_{\min}=\eta_{\max}=2$, so it has the same three free parameters and prior ranges as the truncated power law. The second leaves both indices free, adding two parameters. The truncated power law is recovered as $\eta_{\min},\eta_{\max}\rightarrow\infty$.

The $\alpha$--$\beta$ model rises at short delays and declines as a power law at long delays,
\begin{equation}
p(t_{\rm delay}) \propto \frac{t_{\rm delay}^{\beta}}{(t_{\rm delay}+t_0)^{\beta-\alpha}}.
\label{eq:ab}
\end{equation}
It behaves as $t_{\rm delay}^{\beta}$ for $t_{\rm delay}\ll t_0$ and as $t_{\rm delay}^{\alpha}$ for $t_{\rm delay}\gg t_0$, with its peak at $t_{\rm delay}=\beta t_0/|\alpha|$. Unlike the truncated power law, it assigns non-zero probability to all delays.

The Rician distribution rises to a single peak and has no extended power-law tail,
\begin{equation}
p(t_{\rm delay}) \propto \frac{t_{\rm delay}}{\sigma_{\rm R}^2}
\exp\!\left[-\frac{t_{\rm delay}^2+\nu^2}{2\sigma_{\rm R}^2}\right]
I_0\!\left(\frac{t_{\rm delay}\,\nu}{\sigma_{\rm R}^2}\right),
\label{eq:rice}
\end{equation}
where $I_0$ is the modified Bessel function of the first kind, $\nu$ sets the peak location, and $\sigma_{\rm R}$ sets its width. It tests whether the observations require a long-delay tail.

\subsection{Gaussian Process Model}
\label{app:gp}

The flexible model places a GP prior on the logarithmic DTD amplitudes $\log_{10}a_i$ at ten nodes. Three nodes are anchored at short delays. The node at 1~Myr marks the lower edge of the delay range, the node at 33~Myr lies within the $\lesssim$40~Myr window required for $r$-process enrichment \citep{Chen:2024gwj}, and the node at 80~Myr lies roughly midway between 33 and 184~Myr in $\log_{10}t_{\rm delay}$. The remaining seven are spaced uniformly in $\log_{10}t_{\rm delay}$ between 184~Myr, the minimum delay inferred by \citet{Zevin:2022dbo}, and 13.8~Gyr, so most nodes lie where the host observations constrain the DTD. The short-delay nodes are deliberately sparse, which allows early mergers without imposing structure that the data cannot resolve.

The amplitudes follow a multivariate normal distribution with the squared-exponential covariance of Equation~(\ref{eq:kernel}). We adopt the squared-exponential kernel for its smoothness. Each host constrains the DTD only through its star formation history, which is broad in delay time, so the observations cannot resolve sharp features in the DTD. The kernel also has only two hyperparameters, $\ell$ and $\sigma$, each with a direct interpretation. The inferred short-delay behavior may depend on this choice (Section~\ref{sec:discussion}). Together with $\ell$ and $\sigma$, the model has twelve free parameters.

Adjacent upper nodes differ by a factor of 2 in delay time, or 0.31 in $\log_{10}t_{\rm delay}$. Draws with $\ell<0.31$ vary faster than the nodes can follow, so we discard them. This removes 8\% of the posterior draws, and all GP results use the remaining draws.

\subsection{Sampling}
\label{app:sampling}

All models use the likelihood of Section~\ref{sec:inference} with the same 68 hosts and 100 SFH samples per host. We sample all models with \textsc{dynesty}, stopping each run at $\Delta\ln\mathcal{Z}<0.1$. The SFH samples are redrawn for each run, which scatters each $\ln\mathcal{Z}$ by approximately $\pm1.4$ and each evidence difference by approximately $\pm2.0$. This scatter exceeds the sampling uncertainty of every run.

\begin{table*}
\centering
\caption{GP results for the host subsamples. $N$ is the number of hosts and $N_{\rm SF}$ the number that are star-forming. $t_*$ is the median over hosts of the mass-weighted stellar age. $\alpha$ is the long-delay slope over 136~Myr to 11.4~Gyr, and $\fearly$ is the fraction of mergers below 150~Myr. Both are medians with 90\% credible intervals.}
\label{tab:subsamples}
\begin{tabular}{lccccc}
\hline\hline
Sample & $N$ & $N_{\rm SF}$ & $t_*$ [Gyr] & $\alpha$ & $\fearly$ \\
\hline
All hosts                       & 68 & 56 & 0.7 & $-1.46^{+0.28}_{-0.29}$ & $0.17^{+0.20}_{-0.14}$ \\
Gold                            & 40 & 34 & 0.7 & $-1.39^{+0.34}_{-0.41}$ & $0.15^{+0.23}_{-0.13}$ \\
Spectroscopic redshifts         & 48 & 37 & 1.0 & $-1.28^{+0.26}_{-0.32}$ & $0.07^{+0.13}_{-0.06}$ \\
Gold, spectroscopic redshifts   & 30 & 24 & 1.6 & $-1.22^{+0.33}_{-0.36}$ & $0.06^{+0.14}_{-0.06}$ \\
Photometric redshifts           & 20 & 19 & 0.7 & $-1.71^{+2.13}_{-2.19}$ & $0.93^{+0.07}_{-0.35}$ \\
\hline
\end{tabular}
\end{table*}

\begin{figure*}
    \centering
    \includegraphics[width=\linewidth]{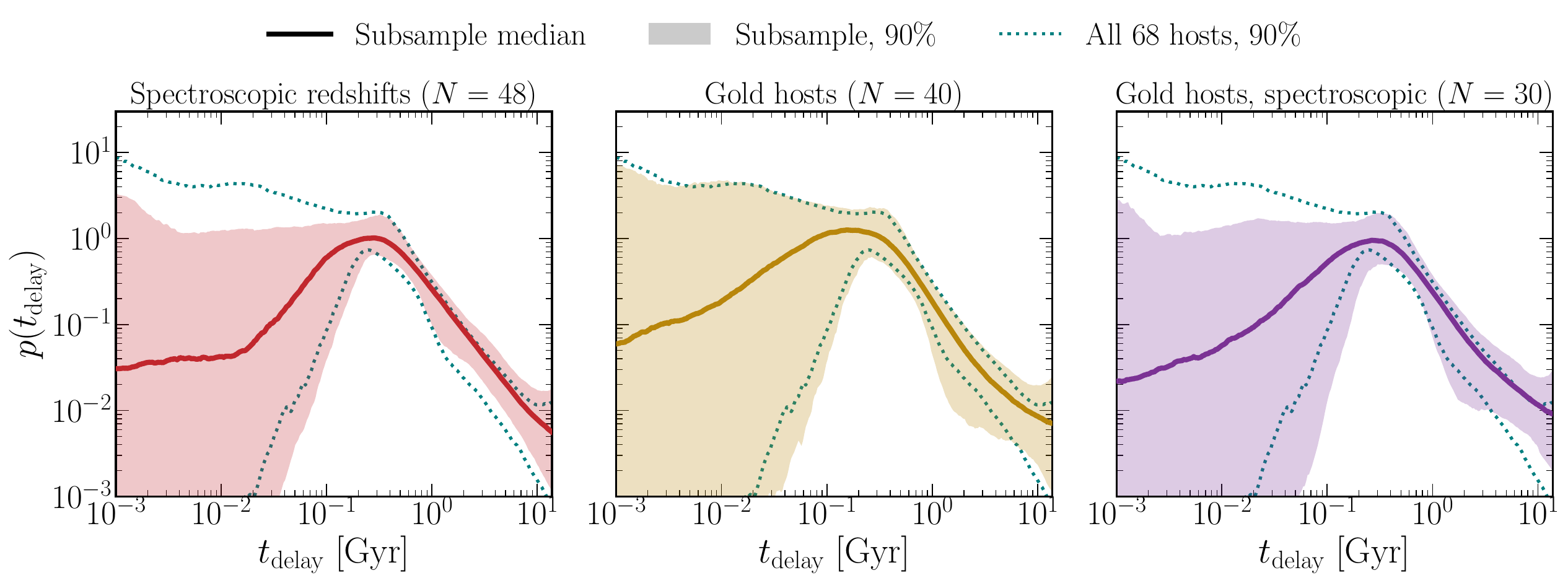}
    \caption{DTDs inferred using the GP model for three subsamples of the sGRB hosts. Solid curves and shaded regions show the median and 90\% credible band for each subsample. Dotted teal curves show the 90\% credible bounds for all 68 hosts.}
    \label{fig:subsamples}
\end{figure*}

\subsection{Model Comparison}
\label{app:comparison}

Table~\ref{tab:evidence} compares the models through their Bayesian evidences and maximum likelihoods. The evidence penalizes each model for the prior volume it does not use, so it depends on the priors in Table~\ref{tab:priors}. The maximum likelihood does not depend on the shape of the priors, only on the allowed parameter ranges, but it rewards flexibility. Reporting both separates a better fit from a smaller prior penalty.

On the scale of \citet{KassRaftery1995}, the two smoothed power laws are mildly favored over the truncated power law, with Bayes factors of approximately 7, and the $\alpha$--$\beta$ model is mildly disfavored, with a Bayes factor of 0.16. All three differences are comparable to the $\pm2.0$ scatter from the SFH samples, so the observations do not establish a preference among the four power-law models. Their maximum likelihoods differ by at most 3.8, confirming that none fits the data substantially better than the others.

The GP has evidence comparable to the truncated power law, $\Delta\ln\mathcal{Z}=-0.3$, despite its much broader prior. Its maximum likelihood exceeds that of the truncated power law by only 2.6. The data therefore do not demand a more complex DTD, but they also do not exclude one.

The Rician distribution is strongly disfavored, with $\Delta\ln\mathcal{Z}=-17.6$, a Bayes factor of $2\times10^{-8}$. Its maximum likelihood is lower by a similar amount, so its poor performance reflects a worse fit rather than a prior penalty. Its rapid decline above its peak at $\sim0.5$~Gyr leaves too little support for mergers in old stellar populations.

The truncated and smoothed power laws and the GP agree closely above $\sim0.3$~Gyr, with long-delay slopes between $-1.5$ and $-1.9$. The $\alpha$--$\beta$ model has a steeper slope, $\alpha=-2.77^{+0.76}_{-1.87}$. All four power-law models peak between 167 and 219~Myr. Their comparable evidences do not imply comparable predictions at short delays, where the host observations constrain the DTD only weakly. Model comparison alone therefore cannot establish a unique minimum delay or determine the fraction of rapidly merging binaries.

\section{Host Subsamples}
\label{app:subsamples}

We repeat the GP inference on three subsamples to test the sensitivity of our results to redshift quality and host association: the 48 hosts with spectroscopic redshifts, the 40 Gold hosts, and the 30 Gold hosts with spectroscopic redshifts. Figure~\ref{fig:subsamples} compares each with the full sample, and Table~\ref{tab:subsamples} lists their properties. Above $\sim0.3$~Gyr, all three agree with the full sample.

At short delays, the Gold subsample gives a fraction of mergers below 150~Myr close to the full-sample value, while the two spectroscopic subsamples give lower fractions, although all values agree within their 90\% credible intervals. The difference is associated with the 20 hosts with photometric redshifts. All but one are star-forming, and their delayed-$\tau$ SFHs favor younger stellar populations than the spectroscopic hosts. Their ages are also less constrained, allowing greater support for mergers at short delays. The inferred early-merger fraction therefore depends on sample selection, although every subsample still permits mergers below 150~Myr. We will investigate the role of the assumed SFH form and of sGRB selection effects in future work.

\end{document}